\documentclass[aps,prl,reprint,amsmath,amssymb,longbibliography]{revtex4-2}
\usepackage[T1]{fontenc}
\usepackage{graphicx}
\usepackage{enumitem}
\usepackage{float}
\begin{document}
\title{High-Frequency Near-Trapping and Relaxation in an Open String}
\author{Piotr Bizo\'n}
\email{piotr.bizon@uj.edu.pl}
\affiliation{Institute of Theoretical Physics,
Jagiellonian University, Krak\'ow, Poland}
\author{Robert Kluszczy\'nski}
\email{robert.kluszczynski@student.uj.edu.pl}
\affiliation{Institute of Theoretical Physics,
Jagiellonian University, Krak\'ow, Poland}
\begin{abstract}
Consider a finite open system that loses energy to an external radiative bath but supports nearly trapped modes with unbounded lifetimes. When no mode is the longest lived, what sets the pace of relaxation? To explore this question, we introduce a simple model: a finite string coupled through a point mass to a semi-infinite string that carries radiation away. At high frequencies, the mass becomes an almost perfect reflector, suppressing energy leakage. We show that the energy decay is governed by how the initial state populates the  increasingly long-lived modes: a universal master formula gives algebraic laws with explicit prefactors for data of finite regularity or incompatible with the boundary dynamics, while smooth compactly supported perturbations relax faster than any power of time yet slower than exponentially (as a stretched exponential for Gevrey-class data).
\end{abstract}
\maketitle

\paragraph{Introduction.}
An open wave system can relax locally while
conserving energy globally: energy initially
concentrated in a bounded region is carried away
by outgoing waves.
A stone thrown into a pond offers a familiar
picture: concentric ripples spread the energy
outward while the surface near the point of
impact gradually returns to rest.
This mechanism of ``dissipation by
dispersion''~\cite{Soffer}
appears in many physical contexts, from
mechanical oscillators coupled to an extended
medium to optical resonators and localized
excitations in nonlinear wave
fields~\cite{Lamb,Lalanne,SofferWeinstein}.
A striking gravitational example is black-hole
ringdown, in which the remnant of a binary merger
relaxes toward a stationary black hole, losing its ``hair'' by emitting
gravitational waves~\cite{GW250114}.

Here we focus on local relaxation mediated by
quasinormal modes: oscillations whose amplitudes
decay as energy leaks out of the bounded region.
If one mode is longer lived than all the others,
its exponential decay eventually dominates the
quasinormal-mode response. Black-hole ringdown illustrates this behavior,
with the fundamental  mode governing
the response after the more rapidly damped
overtones have decayed~\cite{KokkotasSchmidt}.

This work concerns a different regime, in which
mode lifetimes grow without bound and there is
no longest-lived mode.
One mechanism that produces this behavior is
stable trapping. The connection between trapping
and radiative relaxation is a central theme of
classical Lax--Phillips scattering
theory~\cite{LaxPhillips}.
In obstacle scattering, repeated reflections can
trap rays. When the trapping is stable, nearby
rays also remain confined, supporting
high-frequency wave packets with increasingly
long lifetimes and, under suitable assumptions,
scattering resonances approaching the real
axis~\cite{DyatlovZworski}.

A gravitational realization occurs for scalar waves
on Schwarzschild--anti-de Sitter (AdS) black holes.
At high angular momentum, waves can remain confined
between the reflecting conformal boundary and a
centrifugal barrier that suppresses transmission
toward the horizon. The leakage becomes exponentially
small as angular momentum increases, and the
corresponding quasinormal frequencies approach the
real axis exponentially closely~\cite{Gannot}.
Related trapping and slow-decay mechanisms occur for
Kerr--AdS black holes and ultracompact horizonless
objects~\cite{HolzegelSmulevici,Keir,Cardoso}.
Although the escape channel is the horizon in the
AdS black-hole example and infinity in obstacle
scattering, the same question arises: how does
a given initial disturbance excite these
increasingly long-lived modes?

\begin{figure}[t]
\centering
\includegraphics[width=\columnwidth]{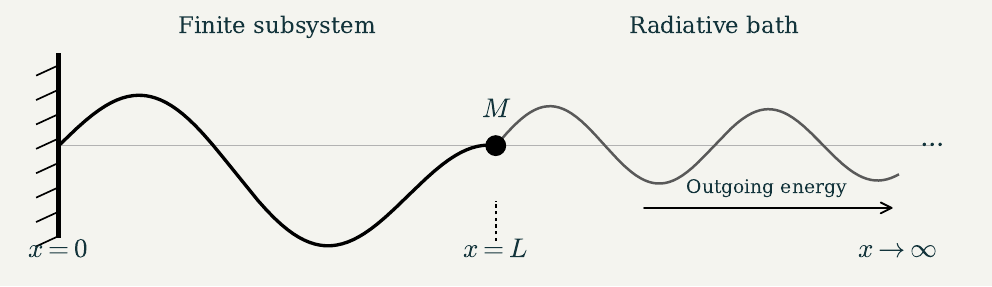}
\caption{The finite string segment and point mass form an open
subsystem. Outgoing waves carry energy into the semi-infinite exterior.
At high frequency the mass is almost perfectly reflecting, producing
long-lived, nearly trapped waves.}
\label{fig:string-mass}
\end{figure}

The aim of this work is to address this question in a very simple setting,
which isolates the essence of the phenomenon from extraneous features, and where the answer can be
worked out explicitly. The model is a finite string segment coupled through a
point mass to a semi-infinite string that carries radiation to infinity
(Fig.~\ref{fig:string-mass}). Since outgoing waves on the semi-infinite string
propagate to infinity without backscattering, the exterior can be replaced
exactly by a dissipative boundary condition at the mass, and the
quasinormal modes are explicit. The inertia of the mass makes it an almost
perfect reflector at high frequencies, so the damping rates of the
quasinormal modes tend to zero with increasing frequency and there is no
spectral gap. The pace of relaxation depends on how the
initial data excite these long-lived high-frequency modes. This raises the
question of whether the quasinormal modes provide a convergent expansion in the
 energy space, so that they can describe
the energy decay.

To derive such an energy-convergent expansion, we compare the
string--mass system with a conservative reference system in which the
string ends on a freely moving mass. The normal modes of the reference
system form an orthonormal basis of the energy space. We show that the
quasinormal modes are quadratically close to these normal modes at high
frequencies and are $\omega$-independent (\emph{i.e.} no nontrivial convergent series of them vanishes). By Bari's theorem~\cite{Bari,Young}, the quasinormal modes together with their conjugates form a Riesz basis (a stable, non-orthogonal basis). Hence every finite-energy state  has
a unique, energy-norm-convergent expansion in quasinormal modes, which we
use to derive the late-time energy decay. Data of finite
regularity or incompatible with the boundary dynamics give power laws with explicit exponents and prefactors, whereas
smooth compactly supported data yield energy decay faster than any inverse power
of time, yet slower than exponentially.

\paragraph{Setup.}
A semi-infinite string  ($x\geq 0$) of tension $T$ and linear density $\rho$ has  its left end
fixed. A point mass $M$ is attached at $x=L$ (Fig.~\ref{fig:string-mass}). The small transverse displacement $u(t,x)$ satisfies for $x\neq L$ the linear wave equation $u_{tt}=c^2 u_{xx}$, where $c=\sqrt{T/\rho}$, with the fixed-end boundary condition $u(t,0)=0$. Continuity
and Newton's law give
\begin{equation}
M\ddot Q=T[u_x(t,L+)-u_x(t,L-)],\qquad Q(t)=u(t,L),
\end{equation}
where $Q(t)$ is the transverse displacement of the point mass.
We initially perturb only the finite segment $(0,L]$ and leave the exterior at
rest; in particular $Q(0)=0$. The exterior motion is exactly
\begin{equation}\label{eq:outgoing}
u(t,x)=Q\!\left(t-\frac{x-L}{c}\right),\qquad x>L,
\end{equation}
where $Q(s)=0$ for $s<0$. Therefore $u_x(t,L+)=-\dot Q/c$, and the point mass motion is governed by
\begin{equation}
M\ddot Q+\rho c\,\dot Q+T u_x(t,L-)=0.
\end{equation}
Conversely, any interior solution satisfying this boundary equation extends via Eq.~\eqref{eq:outgoing} to a solution of the full string–mass system on the half-line. This equivalence is exact because the exterior is initially at rest and no wave is incoming from infinity. 

Measuring length in units of $L$, time in units of $L/c$, and introducing the dimensionless mass  $m=M/(\rho L)$, we get
\begin{subequations}\label{eq:model}
\begin{align}
&u_{tt}=u_{xx}, \qquad 0<x<1,
\qquad u(t,0)=0,
\label{eq:wave}\\
&mu_{tt}(t,1)+u_t(t,1)+u_x(t,1)=0.
\label{eq:mass-bc}
\end{align}
\end{subequations}
The subsystem energy includes the mass:
\begin{equation}\label{eq:energy}
E=\frac12\int_0^1(u_t^2+u_x^2)\,dx+\frac m2u_t(t,1)^2,
\qquad \frac{dE}{dt}=-u_t(t,1)^2.
\end{equation}
The total energy of the string–mass system is conserved: the energy lost locally equals the energy gained by the exterior. The apparent irreversibility comes from the initial conditions: the exterior is initially at rest, whereas reversing the evolution would require an incoming wave arranged to return the radiated energy to the finite segment.  

From this point on we work only with the interior problem; the
exterior enters solely through the boundary condition~\eqref{eq:mass-bc}. We
refer to the string on the segment $[0,1]$ with these boundary conditions as the
\emph{open string}.
\smallskip
\paragraph{Quasinormal modes.}
 To understand how the finite string relaxes, we first determine
its quasinormal frequencies. We seek quasinormal modes of the form
$u(t,x)=e^{-i\omega t}\phi(x)$, where $\omega$ is a complex
frequency. The wave equation and the fixed-end condition give
$\phi(x)=\sin(\omega x)$, up to normalization, while the 
boundary condition~\eqref{eq:mass-bc} yields
\begin{equation}\label{eq:qnm-frequencies}
\cot\omega=m\omega+i.
\end{equation}
We write $\omega_n=\Omega_n-i\gamma_n$, where $\Omega_n$
is the oscillation frequency and $\gamma_n>0$ is the 
damping rate. For fixed $m>0$, setting $\omega_n=n\pi+\delta_n$
and expanding $\cot\delta_n=\delta_n^{-1}-\delta_n/3+\cdots$
gives for $n\to\infty$
\begin{equation}\label{eq:qnm-asymptotics}
\omega_n=n\pi+\frac{1}{mn\pi}
-\frac{i}{m^2(n\pi)^2}+O(n^{-3}).
\end{equation}
Thus the quasinormal
frequencies approach the real axis as $n^{-2}$, and the amplitude
lifetimes $\tau_n=\gamma_n^{-1}\simeq m^2\pi^2n^2$ grow without bound.

The asymptotically vanishing damping rates have a simple
physical origin. For a wave of real frequency $\omega$ incident
on the mass, the  reflection coefficient is
\begin{equation}\label{eq:reflection}
\mathcal R(\omega)=-\frac{m\omega}{m\omega+2i},
\end{equation}
so the mass becomes almost perfectly reflecting
at high frequencies. Between successive encounters
with the mass, a wave travels to the fixed endpoint
and back, taking a dimensionless time of two.
Reflection at the fixed endpoint preserves its
energy, whereas each encounter with the mass
transmits a fraction
\begin{equation}\label{eq:transmission}
1-|\mathcal R(\omega)|^2
=\frac{4}{m^2\omega^2+4}
\end{equation}
of the incident energy into the exterior. At high frequencies, the
energy $e$-folding time is therefore approximately
the round-trip time divided by the small
fractional energy loss per encounter:
\begin{equation}
\tau_E(\omega)\simeq\frac{m^2\omega^2}{2}.
\end{equation}
For $\omega\simeq n\pi$, this agrees with the modal
energy decay time $(2\gamma_n)^{-1}$.
\smallskip
\paragraph{Conservative reference system.}
The reflection picture explains why high-frequency modes are
long-lived. To obtain the resulting energy decay, we must also
determine how an initial disturbance excites these modes. This
requires a mode expansion whose coefficients can be related to the
physical energy.

We construct it by comparing the open string with the same string
attached to a freely moving endpoint mass, with no exterior.
The boundary condition at the mass is then
$mu_{tt}(t,1)+u_x(t,1)=0$, which gives the frequency equation
$\cot k=mk$ with real roots $k_n$. After normalization, the normal modes
of this conservative system form an orthonormal basis of the energy
space. The key property, established in the Appendix, is that the quasinormal
frequencies approach the normal-mode frequencies for $n\to\infty$, 
\begin{equation}\label{eq:conservative-shift}
\omega_n-k_n=-\frac{i}{m^2\pi^2n^2}+O(n^{-3}),
\end{equation}
and the corresponding modes approach the conservative ones at the
same rate. Because this convergence is square-summable, the quasinormal 
modes inherit the basis properties of the conservative ones, as we
now make precise.
\smallskip
\paragraph{Quasinormal mode expansion.}
We work in the complex  energy space
of states $V=(V_1,V_2)$, where $V_1$ is the
displacement and $V_2$ the velocity. We use the
symmetric bilinear form
\begin{equation}\label{eq:bilinear}
B(V,W)
=\int_0^1
\left(V_1'W_1'+V_2W_2\right)\,dx
+m\,V_2(1)W_2(1),
\end{equation}
which defines the energy norm
\begin{equation}\label{eq:energy-norm}
\|V\|^2=B(V,\overline V),
\qquad E(t)=\tfrac12\|U(t)\|^2.
\end{equation}
Here $V_1$ satisfies $V_1(0)=0$.
Since a general $L^2(0,1)$ velocity has no
well-defined endpoint trace, $V_2(1)$ denotes
an independent coordinate representing the
velocity of the point mass. For sufficiently
regular, compatible states, this coordinate
coincides with the endpoint value of the
string velocity.

The quasinormal modes and their conservative
counterparts, indexed by $n\geq0$, are
\[
\begin{aligned}
\Psi_n&=(\phi_n,-i\omega_n\phi_n),
& \phi_n(x)&=\nu_{\omega_n}\frac{\sin(\omega_n x)}{\omega_n},\\
e_n&=(\varphi_n,-ik_n\varphi_n),
& \varphi_n(x)&=\nu_{k_n}\frac{\sin(k_n x)}{k_n},
\end{aligned}
\]
where $\nu_{\omega_n}$ and $\nu_{k_n}$ are such that $\|\Psi_n\|=\|e_n\|=1$.

We now outline the Riesz-basis argument; the
complete proof is given in the Appendix.
We apply Bari's theorem~\cite{Bari}
(see also~\cite[Chap.~1, Sec.~10]{Young})
by establishing two properties:
\begin{itemize}[wide=0pt]
\item The family
$\{\Psi_n,\overline{\Psi_n}\}_{n\geq0}$
is quadratically close to the conservative
orthonormal basis
$\{e_n,\overline{e_n}\}_{n\geq0}$:
\[
\sum_{n=0}^{\infty}
\left(
\|\Psi_n-e_n\|^2
+\|\overline{\Psi_n}-\overline{e_n}\|^2
\right)<\infty.
\]
This follows from
$\|\Psi_n-e_n\|=O(n^{-2})$, proved in the Appendix.

\item $\omega$-independence:
if an energy-norm-convergent series
$\sum_{n=0}^{\infty}
\left(a_n\Psi_n+b_n\overline{\Psi_n}\right)
$ vanishes, 
then $a_n=b_n=0$ for every $n$. This follows by applying the continuous
biorthogonal functionals constructed in the
Appendix, each of which isolates a single
coefficient.
\end{itemize}

By Bari's theorem, these two properties imply
that $\{\Psi_n,\overline{\Psi_n}\}_{n\geq0}$
is a Riesz basis of the interior energy space.
Therefore, every finite-energy interior state
has a unique expansion in these modes,
converging  in the energy norm.

Applying this result to the real-valued initial state and using
the time dependence of the quasinormal modes gives
the expansion
\begin{equation}\label{eq:qnm_expansion}
U(t)=\sum_{n\ge0}
\left[a_n e^{-i\omega_n t}\Psi_n+\mathrm{c.c.}\right],
\end{equation}
which is convergent in the energy norm.
The expansion coefficients are determined by the dual modes
\[
  \widetilde\Psi_n=(\phi_n,+i\omega_n\phi_n),
\]
which are the time-reversed modes and form a biorthogonal family to the
quasinormal modes, i.e.
  $B(\Psi_j,\widetilde\Psi_n)=0$ for $j\neq n$ and 
  $B(\overline{\Psi_j},\widetilde\Psi_n)=0$ for all  $j,n$.
Pairing the expansion of $U(0)$ with $\widetilde\Psi_n$ then gives
\begin{equation}\label{eq:an}
  a_n=\frac{B(U(0),\widetilde\Psi_n)}{B(\Psi_n,\widetilde\Psi_n)} ,
\end{equation}
where the denominator is 
\begin{equation}\label{eq:diag}
  B(\Psi_n,\widetilde\Psi_n)=\nu_{\omega_n}^2\bigl(1+m\sin^2\omega_n\bigr)
  =1+O(n^{-2}),
\end{equation}
as shown in the Appendix.
\smallskip
\paragraph{Energy decay.}
Each quasinormal mode has a lifetime
$\tau_n=\gamma_n^{-1}\simeq m^2\pi^2n^2$, so at time $t$ only modes with
$n\gtrsim\sqrt t$ survive. These high-frequency modes are asymptotically
orthonormal in the energy norm (see Appendix), so a mode and its
conjugate contribute $|a_n|^2e^{-2\gamma_nt}$ to the energy without
interference. Thus, for data exciting infinitely many modes,
\begin{equation}\label{eq:energy_asymptotics}
E(t)\simeq\sum_{n>N}|a_n|^2e^{-2\gamma_nt},\qquad t\to\infty,
\end{equation}
where $N$ is a fixed, sufficiently large cutoff. The finitely many
omitted modes decay exponentially at a fixed rate and are negligible
against this tail.

 Suppose that for large $n$
\begin{equation}\label{eq:large-n}
|a_n|^2\simeq Cn^{-q} \qquad \mbox{with}\quad  q>1,
\end{equation}
understood on average if $|a_n|^2$ oscillates. Rescaling $n$ by $n_t=\sqrt{2t/(m^2\pi^2)}$ turns the sum in
Eq.~\eqref{eq:energy_asymptotics} into a Riemann integral for
$t\to\infty$ which factors into $n_t^{\,1-q}$ times a gamma function:
\begin{equation}\label{eq:master}
\boxed{\;
E(t)\simeq\frac C2\,\Gamma\!\Big(\frac{q-1}{2}\Big)
\Big(\frac{m^2\pi^2}{2t}\Big)^{(q-1)/2}.
\;}
\end{equation}
This master formula translates an algebraic large-$n$ tail of the
squared mode amplitudes into an algebraic late-time decay of
the energy. More general amplitude tails can be treated directly
through the modal sum~\eqref{eq:energy_asymptotics}. We now relate the tail to the regularity and boundary
compatibility of the initial data, and illustrate the resulting
both algebraic and nonalgebraic decay laws with explicit examples.
\smallskip
\paragraph{Regularity and compatibility.}
For simplicity, we restrict attention to initial data with zero
velocity, $U(0)=(f,0)$. The high-frequency amplitudes are determined
by both the interior regularity of $f$ and its compatibility with
the boundary dynamics. As in Fourier analysis, repeated integration
by parts relates their large-$n$ behavior to the differentiability
of $f$. If $f$ is piecewise smooth and its first interior
irregularity is a jump in $f^{(j)}$, this jump contributes an
oscillatory term of order $n^{-j}$ to $a_n$, giving $q=2j$
when it dominates the tail. The amplitudes decay one power of $n$
more slowly than the usual Fourier coefficients of $f$, because
energy normalization introduces a factor proportional to the
mode frequency. 

Integration by parts also produces endpoint terms, so faster
amplitude decay requires both interior smoothness and compatibility
between the initial motion governed by the wave equation and the
boundary dynamics. For zero initial velocity, the initial
acceleration is $f''$, giving the compatibility conditions
$f''(0)=0$ at the fixed end and $m f''(1)+f'(1)=0$ at the mass.
Higher-order conditions follow by differentiating the boundary
equations in time and using $u_{tt}=u_{xx}$.

The first two mismatches determine the leading amplitude tail
for smooth profiles. More precisely, for real-valued
$f\in C^3[0,1]$ with $f(0)=f(1)=0$, define
\[
A_f=\frac{f'(1)}m+f''(1),\qquad B_f=f''(0).
\]
Repeated integration by parts  gives
\begin{equation}\label{eq:compat-amplitudes}
a_n=\frac{(-1)^nA_f-B_f}{\pi^2n^2}+o(n^{-2}).
\end{equation}
If $(A_f,B_f)\ne(0,0)$, the squared amplitudes have an
$n^{-4}$ tail, with coefficient $(A_f^2+B_f^2)/\pi^4$
averaged over even and odd modes. The master formula gives
\begin{equation}\label{eq:generic}
E(t)\simeq
\frac{m^3(A_f^2+B_f^2)}{8\sqrt{2\pi}}\,t^{-3/2}.
\end{equation}
If $A_f=B_f=0$, then  this leading tail vanishes and further
decay depends on additional smoothness and higher-order
compatibility. A smooth profile supported strictly inside
$(0,1)$ satisfies the entire hierarchy automatically and
has modal amplitudes decaying faster than any inverse
power of $n$.
\smallskip
\paragraph{Examples.}
We illustrate how the regularity of initial data selects the decay law
for three unit-energy displacement profiles, each released from rest.
\begin{itemize}[wide=0pt]
\item For the triangular profile
$f_\triangle(x)=\sqrt2\min(x,1-x)$, the slope jump gives
\[
a_n=\frac{2\sqrt2}{\pi n}\sin\frac{n\pi}{2}+O(n^{-2}),
\]
so $|a_n|^2\simeq4/(\pi^2n^2)$ on average and 
the master formula~\eqref{eq:master} yields
\begin{equation}\label{eq:triangle-decay}
E_\triangle(t)\simeq m\sqrt{\frac2\pi}\,t^{-1/2}.
\end{equation}

\item For the sinusoidal profile
$f_{\sin}(x)=(2/\pi)\sin\pi x$, the boundary mismatch
$A_f=-2/m$ gives $|a_n|\simeq2/(m\pi^2n^2)$, hence the master formula gives
\begin{equation}\label{eq:sine-decay}
E_{\sin}(t)\simeq\frac{m}{2\sqrt{2\pi}}\,t^{-3/2}.
\end{equation}

\item For the $C_0^\infty(0,1)$ bump
\begin{equation}\label{eq:bump}
f_b(x)=
\begin{cases}
C_b\exp\!\left[-\dfrac{1}{1-16(x-\frac12)^2}\right],
& \frac14<x<\frac34,\\[4pt]
0,&\text{otherwise},
\end{cases}
\end{equation}
where $C_b$ is fixed by the unit-energy condition, the amplitudes decay faster than any inverse power of $n$, so the master formula~\eqref{eq:master} does not apply. In the Appendix we show that for large $n$
\begin{equation}
  \label{eq:an-bump-main}
  \langle |a_n|^2 \rangle \simeq \frac{1}{4}\,B_b\, n^{1/2}\, e^{-\sqrt{\pi n}},
\end{equation}
where $\langle\cdot\rangle$ denotes the average over the oscillating factors in $|a_n|^2$, which gives the factor $1/4$, and $B_b$ is an explicit constant.
 Inserting~\eqref{eq:an-bump-main} into the modal sum~\eqref{eq:energy_asymptotics}, the competition between the squared amplitude decay $e^{-\sqrt{\pi n}}$ and the damping factor $e^{-2\gamma_n t}\simeq e^{-2t/(m^2 \pi^2 n^2)}$ selects a dominant mode $n_0\propto t^{2/5}$. A saddle-point evaluation around $n_0$ gives (see the Appendix for the derivation and numerical verification)
\begin{equation}
  \label{eq:bump-scale}
  E_b(t) \simeq A_b\, t^{1/2}\, e^{-K t^{1/5}},
\end{equation}
with explicit constants $A_b$ and $K$.

\end{itemize}
It is instructive to compare these findings with abstract general results
on non-uniform stability, i.e.\ decay without a spectral gap. Let $\mathcal A$ be the generator of the evolution
$U(0)\mapsto U(t)$ and $D(\mathcal A)$ its domain; for $U(0)=(f,0)$ this means
$f\in H^2(0,1)$. The Riesz-basis property implies that the resolvent of
$\mathcal A$ grows quadratically with frequency, which by \cite{BD,BT} gives only
the worst-case bound $E(t)\le C\,t^{-1}$ for data in $D(\mathcal A)$. These
results do not cover the triangular profile, which is not in $D(\mathcal A)$.
In contrast, our modal analysis yields the exact decay rates with
explicit prefactors, Eqs.~\eqref{eq:master}, \eqref{eq:generic}--\eqref{eq:sine-decay}, and the stretched-exponential
law~\eqref{eq:bump-scale}.

\smallskip
\paragraph{Summary and outlook.}
 We studied a string coupled to a radiative exterior through a mass. The quasinormal damping rates tend to zero at high frequency, so the spectrum has no gap. Our main result is that the quasinormal modes form a Riesz basis of the full energy space, which we prove by comparison with a conservative reference system and Bari's theorem. This yields a convergent expansion of every finite-energy state. Energy decay is governed by the high-frequency content of the data: data of finite regularity or incompatible with the boundary dynamics decay algebraically, whereas smooth compactly supported perturbations decay faster than any inverse power of time. Since lower modes leak first, the late-time string energy  resides in progressively higher-frequency modes, a kind of linear filtering effect.

 Beyond the open string model, our  approach  may carry over to other open resonators that leak through an element whose reflectivity approaches unity at high frequency. Open optical cavities and photonic structures, where quasinormal-mode expansions are widely used~\cite{Sauvan}, are natural candidates, as are elastic and acoustic systems with localized damping.
 
Quasinormal mode expansions have been extensively  studied in black hole perturbation theory~\cite{KokkotasSchmidt,Ching,Szpak,HintzVasy,Warnick,GasperinJaramillo,Green,BessonJaramillo}. Such expansions typically approximate the solution at late times by finitely many of the least-damped modes, up to an exponentially decaying remainder.  These results hinge on a nonzero spectral gap, that is, on the existence of the least-damped mode.

Our model is closer in spirit to Schwarzschild--AdS, with its reflecting conformal
boundary playing the role of the fixed end of the string and the horizon
that of the mass. There the damping rates also have infimum zero: trapping
of waves by the centrifugal barrier pushes the quasinormal frequencies
exponentially close to the real axis as the angular momentum grows
\cite{Gannot}. As a result, solutions decay only logarithmically in time
\cite{HolzegelSmulevici}. While this analogy is only qualitative and should be taken with caution, it would be interesting to explore whether the approach used here---comparison with a conservative reference system and Bari's theorem---can be adapted to this and related settings.

\smallskip
\paragraph{Acknowledgements.}
We are grateful to  Oleg Evnin for careful reading of an earlier draft and for insightful comments. 
This work benefited from the assistance of AI (Perplexity): after we had constructed the quasinormal mode expansion and obtained the key energy formula~\eqref{eq:energy_asymptotics} using our own  laborious methods, the AI  drew our attention to Bari's theorem, which substantially simplified the derivation. Similarly, we initially arrived at the stretched-exponential form of~\eqref{eq:bump-scale} (without the prefactor $t^{1/2}$ and the explicit constants) using Gevrey-class heuristics, before the AI pointed us to Ref.~\cite{Johnson} on the Fourier transform of the bump function.  The numerical codes for the direct time integration and for the evaluation of the modal sum, used  to verify the analytic  prediction~\eqref{eq:bump-scale}, were written by the AI  in Python and then implemented in Maple, where the authors tested their stability and convergence and generated the reported results. The AI also helped edit the text, checked analytic calculations, and produced the figures. All AI-assisted derivations, references, and numerical results were checked by the authors, who take full responsibility for the content of this paper.

\section*{Appendix}
\subsection*{Proof of the Riesz-basis property}
\paragraph{State space and mode states.}
As in the main text, we write a state as $V=(V_1,V_2)$, with $V_1(0)=0$, and
use $V_2(1)$ to denote the independent endpoint-mass velocity. We equip the
energy space with the inner product
\begin{equation}\label{eq:inner}
\begin{aligned}
\langle V,W\rangle
&=B(V,\overline W)\\
&=\int_0^1\!\left(V_1'\overline{W_1'}+V_2\overline{W_2}\right)dx
+mV_2(1)\overline{W_2(1)}.
\end{aligned}
\end{equation}
so that $\|V\|^2=\langle V,V\rangle$ and $E(t)=\tfrac12\|U(t)\|^2$. The same
space and inner product serve both the open and the conservative system, since
both include the mass term.

To treat the two systems together, replace Eq.~\eqref{eq:mass-bc} by
\begin{equation}\label{eq:eta-bc}
mu_{tt}(t,1)+\eta u_t(t,1)+u_x(t,1)=0,
\end{equation}
so that $\eta=1$ gives the open string and $\eta=0$ its conservative
counterpart. Substitution of the mode ansatz gives
\begin{equation}\label{eq:D}
D_\eta(\omega):=\cos\omega-(m\omega+i\eta)\sin\omega=0.
\end{equation}
For the intermediate calculations we use unnormalized modes, for both values of
$\eta$,
\begin{equation}\label{eq:W}
W_\omega=(\chi_\omega,-i\omega\chi_\omega),
\qquad
\chi_\omega(x)=\frac{\sin(\omega x)}{\omega},
\end{equation}
where $\omega$ is a root of $D_\eta$. They depend analytically on $\omega$ and
yield closed-form pairings. We return to the normalized modes
$\Psi_n$ and $e_n$ when proving the Riesz-basis property below.
 The symmetry $\omega\mapsto-\overline\omega$ corresponds to $W_{-\overline\omega}=\overline{W_\omega}$.
\smallskip
\paragraph{A biorthogonality identity.}
Define the time-reversed mode
\[
\widetilde W_\omega
=(\chi_\omega,+i\omega\chi_\omega)
\]
and the continuous linear functional
\begin{equation}\label{eq:functional}
\begin{aligned}
L_\omega(V)
&:=B(V,\widetilde W_\omega)
=\int_0^1 V_1'\cos(\omega x)\,dx\\
&\quad+i\int_0^1 V_2\sin(\omega x)\,dx
+imV_2(1)\sin\omega.
\end{aligned}
\end{equation}
Direct integration gives
\begin{equation}\label{eq:Lambda}
\Lambda(\omega,\zeta)
:=L_\omega(W_\zeta)
=\frac{\sin(\omega-\zeta)}{\omega-\zeta}
+m\sin\omega\sin\zeta,
\end{equation}
with the quotient on the diagonal understood
by continuity.
If $\omega$ and $\zeta$ are roots of the same
equation $D_\eta=0$, then
$
\sin(\omega-\zeta)
=-m(\omega-\zeta)\sin\omega\sin\zeta$. Consequently,
\begin{equation}\label{eq:identity}
\Lambda(\omega,\zeta)=0\quad(\omega\ne\zeta),
\qquad
\Lambda(\omega,\omega)=1+m\sin^2\omega.
\end{equation}
For real normal-mode frequencies this gives
orthogonality; for complex quasinormal frequencies
it gives biorthogonality.
\smallskip
\paragraph{Normal modes.}
The conservative generator is skew-adjoint with compact resolvent, so its
normalized eigenvectors $e_n = W_{k_n}/\|W_{k_n}\|$, $\|W_{k_n}\|^2 = 1+m\sin^2 k_n$,
and their conjugates form an orthonormal basis of the energy space, where
$k_n\in(n\pi,n\pi+\pi/2)$ solves $\cot k = mk$ for each $n\ge 0$.
\smallskip
\paragraph{Frequency asymptotics and root count.}
We establish Eqs.~\eqref{eq:qnm-asymptotics} and~\eqref{eq:conservative-shift}
and show that the finitely many low-frequency roots of the open and
conservative systems can be paired one to one. We treat $\eta\in[0,1]$ as a
continuous deformation parameter, with $\eta=1$ the open string and $\eta=0$
the conservative one.

The equation $D_\eta(\omega)=0$ implies
\[
e^{2i\omega}
=\frac{m\omega+i(\eta+1)}{m\omega+i(\eta-1)}
=1+O(|\omega|^{-1}),
\]
so every large root has the form $\omega=n\pi+\delta$ with $\delta=O(n^{-1})$,
uniformly in $\eta\in[0,1]$. For large $n$, the equivalent fixed-point equation
\[
\delta=\arctan\!\left[\frac{1}{m(n\pi+\delta)+i\eta}\right]
\]
is a contraction on $|\delta|\le 2/(mn\pi)$. Hence $D_\eta$ has a unique root
near $n\pi$,
\begin{equation}\label{eq:zeta}
\omega_n(\eta)=n\pi+\frac{1}{mn\pi}-\frac{i\eta}{m^2\pi^2 n^2}+O(n^{-3}),
\end{equation}
uniformly in $\eta\in[0,1]$. Setting $\eta=0$ and $\eta=1$ gives the stated
asymptotics for $k_n$ and $\omega_n$.

For large $N$, every root with $n>N$ satisfies $|\omega-n\pi|\le C/N$, with
$C$ independent of $\eta$ and $N$. Such roots stay a distance of at least
$\pi/2-C/N$ from the circle $|\omega|=(N+\tfrac12)\pi$, so no root crosses it
as $\eta$ varies. 
 By the
argument principle, both systems therefore have the same number of roots inside
it, namely $2N+2$. The open string roots lie strictly below the real axis, since the
energy identity gives $\operatorname{Im}\omega\,\|W_\omega\|^2=-|\sin\omega|^2<0$,
and, as shown below, no root is purely imaginary. Together with the equal root
counts, the symmetry $\omega\mapsto-\overline{\omega}$ then pairs the finitely
many low-frequency quasinormal modes with their conservative counterparts.
\smallskip
\paragraph{Simplicity and nonvanishing pairings.}
At a root of $D_1$ we have $\sin\omega\neq0$, since $\sin\omega=0$ would force
$\cos\omega=0$ as well, and
\[
1+m\sin^2\omega=-D_1'(\omega)\sin\omega .
\]
If this quantity vanished, the root equation would give $(m\omega+i)^2=-(m+1)$,
forcing $\omega$ to be purely imaginary. But for $r\ge0$,
\begin{align*}
D_1(ir)&=\cosh r+(mr+1)\sinh r>0,\\
D_1(-ir)&=e^{-r}+mr\sinh r>0, 
\end{align*}
so $D_1$ has no purely imaginary root. Hence $D_1'(\omega_n)\neq0$, every
quasinormal frequency is simple, and
\[
L_{\omega_n}(W_{\omega_n})=1+m\sin^2\omega_n\neq0 .
\]
\smallskip
\paragraph{The Riesz-basis property.}
We now return to the normalized modes of the main text,
\[
\Psi_n=\nu_{\omega_n}W_{\omega_n},
\qquad
e_n=\nu_{k_n}W_{k_n},
\]
where $\nu_{\omega_n}=\|W_{\omega_n}\|^{-1}$ and $\nu_{k_n}=\|W_{k_n}\|^{-1}$ are
the real, positive normalization constants of the main text. Thus
$\|\Psi_n\|=\|e_n\|=1$.

By Bari's theorem, quadratic closeness to an
orthonormal basis and $\omega$-independence
imply the Riesz-basis property
\cite{Bari,Young}.
We now verify these conditions:
\begin{itemize}[wide=0pt]
\item
The energy-space components of $W_\omega$
have uniformly bounded $\omega$-derivatives
in a fixed horizontal strip.
Hence
\[
\|W_{\omega_n}-W_{k_n}\|
\le C|\omega_n-k_n|=O(n^{-2}).
\]
Since
$\|W_{k_n}\|^2=1+m\sin^2k_n=1+O(n^{-2})$,
the preceding estimate also gives
$\|W_{\omega_n}\|=1+O(n^{-2})$, hence
$\nu_{\omega_n}=1+O(n^{-2})$ and normalization preserves the estimate. This yields
\[
\|\Psi_n-e_n\|=O(n^{-2}),
\qquad
\sum_n\|\Psi_n-e_n\|^2<\infty.
\]
The same holds for the conjugate modes.

\item To prove $\omega$-independence, suppose that
\[
\sum_n(c_n\Psi_n+d_n\overline{\Psi_n})=0,
\]
with convergence in the energy norm.
Applying the continuous functional $L_{\omega_j}$
and using Eq.~\eqref{eq:identity} gives $c_j=0$,
since the diagonal pairing is nonzero.
Similarly, applying $L_{-\overline{\omega_j}}$
gives $d_j=0$.
\end{itemize}
By Bari's theorem,
$\{\Psi_n,\overline{\Psi_n}\}_{n\ge0}$
forms a Riesz basis of the interior energy space.
\smallskip
\paragraph{Excitation coefficients.}
Applying $L_{\omega_n}$ to the initial-state
expansion gives
\begin{equation}\label{eq:an-L}
a_n=\frac{L_{\omega_n}(U(0))}
{\nu_{\omega_n}(1+m\sin^2\omega_n)}
=[1+O(n^{-2})]L_{\omega_n}(U(0)),
\end{equation}
where we used $\sin\omega_n=O(n^{-1})$,
$\|W_{\omega_n}\|=1+O(n^{-2})$, and hence
$\nu_{\omega_n}=1+O(n^{-2})$.

\subsection*{Modal energy asymptotics}
Let $N$ be a sufficiently large mode cutoff.
For any square-summable sequence $(b_n)$, the estimate $\|\Psi_n-e_n\|=O(n^{-2})$
and Cauchy--Schwarz give
\[
\left\|\sum_{n>N}b_n(\Psi_n-e_n)\right\|
\le C N^{-3/2}
\left(\sum_{n>N}|b_n|^2\right)^{1/2}.
\]
The same estimate holds for the conjugate modes.
Since $\{e_n,\overline{e_n}\}$ is orthonormal,
combining these estimates yields
\begin{equation}\label{eq:nearorth}
\begin{aligned}
&\left\|\sum_{n>N}
(b_n\Psi_n+c_n\overline{\Psi_n})\right\|^2\\
&\qquad=[1+O(N^{-3/2})]
\sum_{n>N}(|b_n|^2+|c_n|^2).
\end{aligned}
\end{equation}
For the solution~\eqref{eq:qnm_expansion},
define the high-frequency part 
\[
U_{>N}(t)
:=\sum_{n>N}
\left[a_ne^{-i\omega_nt}\Psi_n+\mathrm{c.c.}\right].
\]
Applying Eq.~\eqref{eq:nearorth} with
$b_n=a_ne^{-i\omega_nt}$ and
$c_n=\overline{b_n}$ gives
\[
\frac12\|U_{>N}(t)\|^2
=[1+O(N^{-3/2})]
\sum_{n>N}|a_n|^2e^{-2\gamma_nt}.
\]
Thus the energy of the high-frequency part
is approximated by the sum of the individual
modal energies, with a relative error tending
to zero as $N\to\infty$, uniformly in time.
For brevity, denote this sum by
\[
S_N(t):=\sum_{n>N}|a_n|^2e^{-2\gamma_nt}.
\]
If infinitely many modes are excited,
$S_N(t)$ decays more slowly than any fixed
exponential.
Indeed, for every $\alpha>0$, one can choose
an excited mode $k>N$ with $\gamma_k<\alpha$,
so
\[
e^{2\alpha t}S_N(t)
\ge |a_k|^2e^{2(\alpha-\gamma_k)t}\to\infty.
\]
The finitely many modes with $n\le N$
decay exponentially, and their contribution,
including interference with the tail,
is therefore negligible.
Hence
\[
\frac{E(t)}{S_N(t)}
=1+O(N^{-3/2})+o(1),
\qquad t\to\infty.
\]
Since changing a fixed cutoff alters $S_N(t)$
by only finitely many exponentially decaying
terms, negligible against the tail, letting
$N\to\infty$ after $t\to\infty$ proves
Eq.~\eqref{eq:energy_asymptotics}.

\subsection*{Stretched-exponential decay for the smooth bump}

For the initial displacement~\eqref{eq:bump} and zero initial velocity,
Eq.~\eqref{eq:an-L} gives
\[
a_n=[1+O(n^{-2})]\int_0^1 f_b'(x)\cos(\omega_n x)\,dx .
\]
Integration by parts, with vanishing endpoint terms, yields
\[
a_n=[1+O(n^{-2})]\,\omega_n\int_0^1 f_b(x)\sin(\omega_n x)\,dx .
\]
Substitution $y=4(x-\tfrac12)$ gives
\[
\int_0^1 f_b(x)\sin(\omega x)\,dx=\frac{C_b}{4}\sin(\omega/2)\,F(\omega/4),
\]
where
\[
F(k)=\int_{-1}^1 e^{-1/(1-y^2)}\cos(ky)\,dy .
\]
Johnson~\cite{Johnson} derived the large-$k$ asymptotics of this integral by the
saddle-point method, obtaining, for real $k\to+\infty$,
\[
F(k)=2^{3/4}\sqrt{\pi}\,e^{-1/4}k^{-3/4}e^{-\sqrt{k}}
\left[\cos\theta(k)+O(k^{-1/2})\right],
\]
with $\theta(k)=k-\sqrt{k}-\frac{3\pi}{8}$.
Because $F$ is entire and $\operatorname{Im}\omega_n=O(n^{-2})$, the same
asymptotics hold at $k=\omega_n/4$. With the prefactor $\omega_n=n\pi+O(n^{-1})$, the squared modal amplitudes are
\begin{equation}\label{eq:an-bump}
|a_n|^2=B_b\,
n^{1/2}e^{-\sqrt{\pi n}}\,s_n\,[1+O(n^{-1/2})],
\end{equation}
where $B_b=\sqrt2\,\pi^{3/2}e^{-1/2}C_b^2$ and $s_n=\sin^2\!\frac{\omega_n}{2}\,\cos^2\theta_n$
with $\theta_n=\theta(\omega_n/4)$. For even $n$, $\sin^2(\omega_n/2)=O(n^{-2})$ is negligible, while for odd $n$ it is close to $1$. Between consecutive odd $n$, $\theta_n$ shifts by about $\pi/2$, so $\cos^2\theta_n$ alternates with $\sin^2\theta_n$ and averages to $1/2$. Averaging over all $n$ therefore gives $\langle s_n\rangle=\tfrac12\cdot\tfrac12=\tfrac14$.

We now evaluate the modal energy sum~\eqref{eq:energy_asymptotics}. Replacing
$s_n$ by its local average $\langle s_n\rangle=1/4$ gives 
\begin{equation}\label{eq:bump-integral}
E_b(t)\approx \frac{B_b}{4}\int_0^\infty n^{1/2}e^{-\Phi_t(n)}\,dn,
\end{equation}
where
\[
\Phi_t(n)=\sqrt{\pi n}+\frac{2t}{m^2\pi^2n^2}.
\]
The exponent $\Phi_t(n)$ has a unique minimum at
\begin{equation}\label{eq:n0}
n_0=\frac{1}{\pi}\left(\frac{8t}{m^2}\right)^{2/5}.
\end{equation}
Expanding to second order about $n_0$ gives 
\begin{equation}\label{eq:Phi}
\Phi_t(n)\approx Kt^{1/5}+\frac{5\sqrt\pi}{8 n_0^{3/2}}\,(n-n_0)^2,
\quad
 K=\frac54\left(\frac{8}{m^2}\right)^{1/5}.
\end{equation}
The dominant region has width $O(n_0^{3/4})$, which is small compared
with $n_0$ but contains many modes, so replacing $s_n$ by its local average is
justified. Over this region the cubic term is $O(n_0^{-1/4})$ and the
$O(n^{-3})$ corrections to $\omega_n$ contribute $O(t^{-1/5})$ to the exponent,
so both are negligible. Replacing $n^{1/2}$ by $n_0^{1/2}$ and evaluating the
Gaussian integral gives
\[
\int_0^\infty n^{1/2}e^{-\Phi_t(n)}\,dn
\approx\sqrt{\frac85}\,\pi^{1/4}n_0^{5/4}e^{-Kt^{1/5}}.
\]
Substituting~\eqref{eq:n0} gives
\begin{equation}\label{eq:bump-scale-a}
E_b(t)\simeq A_b\,t^{1/2}e^{-Kt^{1/5}},
\quad
A_b
=\frac{2}{m}\sqrt{\frac{2\pi}{5}}\;e^{-1/2}\,C_b^2 ,
\end{equation}
which is Eq.~\eqref{eq:bump-scale} of the main text.

\subsection*{Numerical verification of the decay law~\eqref{eq:bump-scale}}

We report on two independent numerical computations of the energy $E(t)$ for the compact-bump initial data~\eqref{eq:bump}, and compare them with the stretched-exponential law~\eqref{eq:bump-scale}.
\smallskip
\paragraph{Direct numerical integration.}
 The general solution of $u_{tt}=u_{xx}$ with  boundary condition $u(t,0)=0$ is
\begin{equation}
 u(t,x)=p(t+x)-p(t-x),
\end{equation}
with $p$ to be determined from initial data.  Letting $q=p'$, we get
\begin{align}
 u_t&=q(t+x)-q(t-x),\label{eq:ut}\\
 u_x&=q(t+x)+q(t-x),\label{eq:ux}\\
 u_{tt}&=q'(t+x)-q'(t-x).
\end{align}
Inserting these at $x=1$ in Eq.~\eqref{eq:mass-bc}, the terms $\mp q(t-1)$ in $u_t$ and $u_x$ cancel and
\begin{equation}
 m\,[q'(t+1)-q'(t-1)]+2\,q(t+1)=0 .
\end{equation}
With $s=t+1$ this is the delay equation
\begin{equation}
 m\,q'(s)+2\,q(s)=m\,q'(s-2),\qquad s\ge1.
 \label{eq:delay}
\end{equation}
The delay 2 is the round-trip time $0\to1\to0$. For $m\to0$ it gives $q=0$ (the condition $u_t+u_x=0$ absorbs every wave); for $m\to\infty$ it gives $q'(s)=q'(s-2)$ (reflection).

At $s=1$ the right-hand side of Eq.~\eqref{eq:delay} involves $q(-1)$, so $q$ must be given on $-1\le s\le1$. The condition $u_t(0,x)=0$ gives $q(x)=q(-x)$ by Eq.~\eqref{eq:ut}, and $u_x(0,x)=f'(x)$ gives $2q(x)=f'(x)$ for $0<x<1$ by Eq.~\eqref{eq:ux}. Hence
\begin{equation}
 q(s)=\tfrac12 f'(|s|),\qquad -1\le s\le1 .
 \label{eq:hist}
\end{equation}
Equation~\eqref{eq:delay}, imposed for $s\ge1$, then determines $q$ for all $s>1$.
The solution is then reconstructed from $q$ as
\begin{equation}
 u(t,x) = \int_{t-x}^{t+x} q(s)\,ds .
 \label{eq:recon}
\end{equation}
The state at time $t$ on $[0,1]$ is thus encoded in $q$ on the window $[t-1,t+1]$; the interior is transported along characteristics and the mass enters only through Eq.~\eqref{eq:delay}. 
The mass displacement is $u(t,1)=\int_{t-1}^{t+1}q\,ds$, and its velocity is $V(t)\equiv u_t(t,1)=q(t+1)-q(t-1)$. From $u_t^2+u_x^2=2[q(t+x)^2+q(t-x)^2]$, the energy is
\begin{equation}
 E(t)=\int_{t-1}^{t+1}q(s)^2\,ds+\tfrac m2\,V(t)^2 .
 \label{eq:energy-q}
\end{equation}
Let $\lambda=2/m$. In terms of $V$, Eq.~\eqref{eq:delay} reads $V'(s)=-\lambda\,q(s)$, where $V(s)\equiv V(t{=}s{-}1)$. Since $q(s)=V(s)+q(s-2)$, this gives the system
\begin{equation}
\begin{aligned}
 V'(s)&=-\lambda\,[\,q(s-2)+V(s)\,],\\
 q(s)&=q(s-2)+V(s),
\end{aligned}
\label{eq:V}
\end{equation}
with $V(1)=q(1)-q(-1)=0$, because $q$ is even by Eq.~\eqref{eq:hist}. Here $q(s-2)$ is known from the previous block, so $V$ obeys a linear ODE with a given source. We integrate this system numerically by advancing it block by block, starting from the history~\eqref{eq:hist}.

 Choose $h$ such that $n_h=2/h$ is an integer, and set $s_j=-1+jh$, $q_j=q(s_j)$, so that $q(s_j-2)=q_{j-n_h}$. The history~\eqref{eq:hist} gives $q_j$ for $j=0,\dots,n_h$, i.e.\ for $s\in[-1,1]$. For the remaining steps ($s_j\ge 1$) we replace the source $q(s-2)$ in the first equation of Eqs.~\eqref{eq:V} by its linear interpolation between $q_{j-n_h}$ and $q_{j+1-n_h}$. The resulting linear ODE for $V$ can then be solved exactly over one step, which gives
\begin{align}
 V_{j+1}&=e^{-\lambda h}V_j-\lambda\,[\,w_0\,q_{j-n_h}+w_1\,q_{j+1-n_h}\,],\\
 q_{j+1}&=q_{j+1-n_h}+V_{j+1},
\end{align}
with $V_{n_h}=0$ and the weights
\begin{equation}
 w_1=\tfrac1\lambda-\tfrac{1-e^{-\lambda h}}{\lambda^2h},\qquad
 w_0=\tfrac{1-e^{-\lambda h}}{\lambda}-w_1 .
\end{equation}
The energy~\eqref{eq:energy-q} is evaluated by applying the trapezoid rule to $q^2$ over the stored window of length 2 (one block) and adding $\tfrac m2V^2$. The scheme is explicit; the observed convergence in $h$ is described below. At any time, the stored window also gives $u_t$, $u_x$ and $u$ on $[0,1]$ through Eq.~\eqref{eq:recon}.
\smallskip
\paragraph{Modal sum.}
Quasinormal frequencies are the roots $\omega_n$ of $\cot\omega=m\omega+i$ with $\operatorname{Re}\omega_n>0$ (hence $\operatorname{Im}\omega_n<0$), ordered by increasing real part, $n=0,\dots,n_{\max}-1$. The solution for the initial data $u(0,x)=f(x)$, $u_t(0,x)=0$ is
\[
 u(t,x)=2\,\mathrm{Re}\sum_{n=0}^{n_{\max}-1}c_n\,e^{-i\omega_nt}\sin(\omega_nx),
 \]
 where
 \[
 c_n=\frac{\int_0^1f'(x)\cos(\omega_nx)\,dx}{\omega_n\,(1+m\sin^2\omega_n)} ,
\]
which is Eq.~\eqref{eq:an-L} written for unnormalised modes. The velocity of the mass is $u_t(t,1)$. In the energy, $u_t$ and $u_x$ follow by differentiating the sum, and
\begin{equation}
 E(t)=\mathrm{Re}\,(p^{T}G_1p)+p^{T}G_2\bar p,\qquad p_n=c_ne^{-i\omega_nt}.
\end{equation}
with
\begin{align}
 (G_1)_{nk}&=\omega_n\omega_k\Big[\tfrac{\sin(\omega_n+\omega_k)}{\omega_n+\omega_k}-m\sin\omega_n\sin\omega_k\Big],\\
 (G_2)_{nk}&=\omega_n\bar\omega_k\Big[\tfrac{\sin(\omega_n-\bar\omega_k)}{\omega_n-\bar\omega_k}+m\sin\omega_n\sin\bar\omega_k\Big].
\end{align}
Roots were found by Newton's method from the real roots of $\cot k=mk$; integrals use the periodic trapezoid rule with $J=20000$ nodes on $[1/4,3/4]$.
The sum is truncated at a mode cutoff $n_{\max}$, chosen large enough that the results are stable: increasing $n_{\max}$ does not change the energy within the accuracy reported below.
 \smallskip
\paragraph{Results.}
Table~\ref{tab:compare} compares the direct and modal computations for $m=1$; they agree to $10^{-7}$ for $t<10^4$.

\begin{table}[H]
\caption{Energy $E(t)$ for the bump data, $m=1$. Direct: $h=0.000625$. Modal: mode cutoff $n_{\max}=2000$ large enough for convergence, $J=20000$ nodes.}
\label{tab:compare}
\begin{ruledtabular}
\begin{tabular}{lccc}
$t$ & $E_{\rm direct}$ & $E_{\rm modal}$ & rel.\ diff.\\\hline
4 & $8.89163\times10^{-1}$ & $8.89163\times10^{-1}$ & $3.7\times10^{-9}$\\
10 & $7.76220\times10^{-1}$ & $7.76220\times10^{-1}$ & $9.8\times10^{-9}$\\
$10^2$ & $2.85680\times10^{-1}$ & $2.85680\times10^{-1}$ & $1.6\times10^{-7}$\\
$10^3$ & $4.16275\times10^{-2}$ & $4.16275\times10^{-2}$ & $3.7\times10^{-8}$\\
$10^4$ & $1.36781\times10^{-3}$ & $1.36781\times10^{-3}$ & $2.0\times10^{-7}$\\
$10^5$ & $3.62576\times10^{-6}$ & $3.62579\times10^{-6}$ & $9.6\times10^{-6}$\\
$10^6$ & $1.66505\times10^{-10}$ & $1.66594\times10^{-10}$ & $5.4\times10^{-4}$\\
$10^7$ & --- & $1.19756\times10^{-17}$ & ---\\
\end{tabular}
\end{ruledtabular}
\end{table}

\begin{figure*}[t]
\includegraphics[width=0.48\textwidth]{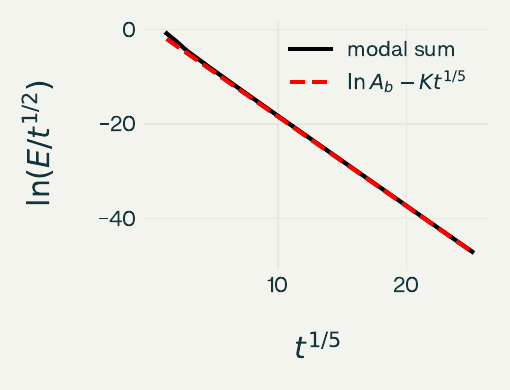}\hfill
\includegraphics[width=0.48\textwidth]{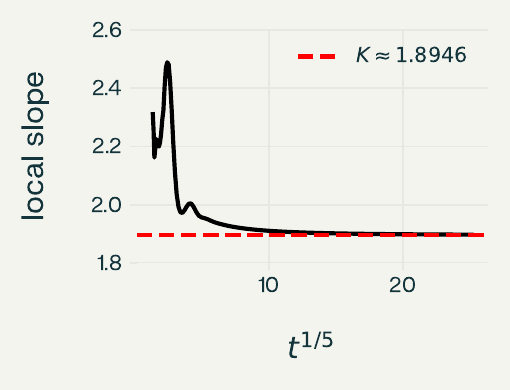}
\caption{(a) Modal sum for the bump data, $m=1$: $\ln(E/t^{1/2})$ versus
$t^{1/5}$; dashed line: $\ln A_b-Kt^{1/5}$ with $A_b=1.660$. (b) Local slope
$-d\ln(E/t^{1/2})/d(t^{1/5})$; dashed line: $K\approx1.8946$.}
\label{fig:exponent}
\end{figure*}

Figure~\ref{fig:exponent} tests the decay law~\eqref{eq:bump-scale}. The ratio
$R(t)=E_b(t)/\bigl(t^{1/2}e^{-Kt^{1/5}}\bigr)$ decreases from $5.416$ at $t=4$
to $1.766$ at $t=10^7$. The local slope of $\ln(E_b/t^{1/2})$ versus $t^{1/5}$
approaches $K$ (Fig.~\ref{fig:exponent}b) and reaches $1.897$ at $t=10^7$,
within $0.13\%$ of $K=1.8946$. This supports the exponent $1/5$ and the value
of $K$. Richardson extrapolation of $R(t)$ for $10^{3}\le t\le10^{7}$ gives
$R\to A_b\simeq1.66$ for $m=1$ (Fig.~\ref{fig:exponent}a), in agreement with
the closed form~\eqref{eq:bump-scale-a}.

We checked that both computations converge. For the direct integration, halving $h$ reduces the difference from the modal sum by a factor of $4$ at moderate times, as expected for a second-order scheme, and by a factor of about $16$ for $t\gtrsim10^4$, indicating that the late-time energy, which is controlled by the damping rates, converges faster than the scheme's nominal order. The error grows with $t$, so large-$t$ values require small $h$, and the direct integration cannot be used reliably beyond $t\approx10^6$ at a reasonable cost; its purpose here is only to test the modal sum at moderate times. The modal sum, in contrast, is stable under increases of the mode cutoff $n_{\max}$ and of the number of nodes $J$ (relative change below $10^{-8}$ for $t\le10^7$), and it is  used to reach larger $t$. Its limitation is the floating-point precision: in double precision it becomes unreliable for $E\lesssim10^{-28}$, i.e.\ $t\gtrsim10^8$ for $m=1$; larger $t$ would require extended precision.

\end{document}